\pdfoutput=1
\documentclass[11pt,b5paper]{article}

\usepackage{tarsney}
\DeclareSourcemap{\maps[datatype=bibtex]{\map[overwrite]{\step[fieldset=abstract, null]\step[fieldset=file, null]}}}
\DeclareLabeldate{\field{origdate}\field{date}\field{year}\field{eventdate}\field{pubstate}\literal{nodate}}
\DeclareCiteCommand{\citeyear}{\usebibmacro{prenote}}{\printfield{labelyear}\printfield{extradate}}{\multicitedelim}{\usebibmacro{postnote}}

\newcommand{\papertitle}{The Value of Variety}
\title{\papertitle}
\hypersetup{pdftitle={\papertitle}}
\author{William MacAskill and Christian Tarsney}
\date{December 2026}
\hypersetup{pdfauthor={William MacAskill and Christian Tarsney}}

\begin{document}

    \maketitle

	\begin{abstract}
		If a standard additive theory of value like total utilitarianism is true, then the best attainable world may be one of vast, cosmic uniformity: We identify the type of mind, and type of life, that converts energy into wellbeing as efficiently as possible, and produce as many lives of that exact type as we can, across the reachable universe. But the claim that this sort of universal monoculture is the best possible future is deeply counterintuitive: the value of such a future seems greatly diminished by its lack of variety. In this paper, we develop a formal theory of value, \emph{saturationism}, that encodes our intuitive preference for variety. This theory has other attractive features as well: It can escape the Repugnant Conclusion at surprisingly modest cost, and avoids various drawbacks of other natural strategies for incorporating variety into formal axiology.

	\end{abstract}

\section{The Monoculture Problem}
\label{s:intro}

Consider two possible worlds:

\begin{description}
    \item[Variety] A vast number of individuals all lead very good lives. Moreover, these individuals and the lives they lead are extraordinarily diverse---they exhibit a vast range of physical forms, personalities, interests, talents, and personal accomplishments. Despite their great number, no two individuals in this world are identical or even very much alike---or at least, having a near-duplicate is rare enough to itself be a notably distinctive characteristic. On the other hand, despite this diversity, inequality is relatively limited---all the lives in this world are very good, and the best lives are only modestly better than the worst.

    \item[Homogeneity] The same vast number of individuals exist as in Variety. But each of them is a qualitatively identical copy of, and exactly as well off as, the best-off individual in Variety. That is, every individual in Homogeneity has the same physical and psychological characteristics as every other, and experiences the same (overwhelmingly positive) life history.
\end{description}

Most people will intuit, we think, that Variety is better than Homogeneity. But surprisingly, to the best of our knowledge, there is no extant formal axiology that supports this verdict. For instance, standard versions of both total utilitarianism (which identifies the value of a world with the sum of every individual's welfare) and average utilitarianism (which identifies the value of a world with \textit{average} individual welfare) prefer Homogeneity to Variety. The same goes for a wide range of more esoteric axiologies, like variable-value utilitarianism \citep{hurka1983value,ng1989future}, critical-level utilitarianism \citep{blackorby1997critical,blackorby2005population,broome2004weighing}, prioritarianism \citep{weirich1983utility,parfit1984reasons}, and all standard forms of egalitarianism \citep[e.g.][]{fleurbaey2010assessing,asheim2014escaping,buchak2017taking}.
Since the same number of individuals exist in both worlds, this also holds true for same-number-restricted versions of all the above views \citep[e.g.][]{bader2022person}. Extreme person-affecting views that regard any two worlds with different individuals in them as incomparable
won't imply that Homogeneity is better than Variety, but they don't imply that Variety is better than Homogeneity either.\footnote{Formally, the conclusion that Homogeneity is better than Variety can be derived from Pareto,
Anonymity,
and Transitivity, as we'll discuss in \S \ref{s:paretoAndAnonymity}.
Views that refuse to compare worlds with different individuals will reject Anonymity, but still typically accept Weak Anonymity (the principle that, if $w_1$ and $w_2$ contain the same number of individuals at each welfare level, then neither world is better than the other). Pareto, Weak Anonymity, and Transitivity together entail that Variety is not better than Homogeneity.

More fundamentally, though, the reason why no standard formal axiology prefers Variety to Homogeneity is that there is nothing to recommend Variety over Homogeneity \textit{besides} its greater variety, and these views are insensitive to variety. Indeed, they're articulated in a formal framework that has no way of representing any form of variety beyond welfare inequality or incomparability.}

Human societies to date have not faced choices anything like the choice between Variety and Homogeneity. Humans being what we are, there has been only so much that even the most powerful states or religious institutions could do to suppress (or augment) our natural diversity of personalities, tastes, and intellectual predilections, although many oppressive institutions throughout human history have tried their best. But more importantly, we have not historically faced many \textit{tradeoffs} between variety on the one hand and other desiderata like total welfare, average welfare, or equality on the other. Attempts to suppress variation in human societies have reliably resulted in reductions of both welfare and equality. The most plausible tradeoff we've faced to date is between economic growth and the preservation of biodiversity, a tension that has become widely recognized only in the last few decades.\footnote{Whether there is a genuine tradeoff between welfare and variety here depends primarily on whether economic growth in fact increases total or average welfare when the welfare of wild and farmed animals is taken into account---a complex and difficult question.}

In the near future, however, new technologies may confront us with much sharper tradeoffs. We may face choices where standard theories of value, which give no weight to variety, recommend pursuing outcomes characterized by extreme uniformity, even though more intuitively appealing outcomes involving much greater variety are also feasible.

First, emerging technologies may enable both extreme variety and extreme uniformity of forms of life, far beyond what even the most determined social engineer could achieve today. The advent of true digital minds may open up vast new vistas in the space of possible minds and lives, enabling myriad cognitive architectures, experiences, and achievements beyond the reach of any existing terrestrial species. But it will also enable precise duplication of minds, experiences, and entire lives on a potentially astronomical scale.
Similar possibilities for both variety and uniformity may be opened up by genetic engineering and other biotechnologies. In both cases, our greater ability to create minded beings to precise specifications widens the range of feasible social outcomes in many directions simultaneously.

Second, it seems very likely that under these conditions, a ``social planner'' who simply aimed to maximize total welfare (or average welfare, total priority-adjusted welfare, etc) without regard for variety would choose to create a world of extreme uniformity, containing vast numbers of copies of one or a few ``optimal'' types of minds. Indeed, one might naively expect that such a planner would identify a single maximally efficient way of converting mass and energy into positive welfare, and create as many copies of that optimal design as possible with the resources available to it.\footnote{In the context of a hedonistic theory of value, this is sometimes described as ``tiling the universe with hedonium'', where ``hedonium'' is a hypothetical substance that converts energy into pleasure as efficiently as possible; more ecumenically, we might substitute ``valorium'', a substance that converts energy into \textit{value} at maximal efficiency.}

Thus we may as a civilization face choices where, on the one hand, a world like Variety is open to us; but on the other hand, if we assign no axiological significance to variety, we will end up with a world much like Homogeneity, a vast cosmic field of just one or a few types of highly optimized minds, repeated ad infinitum, that instantiates only a tiny fraction of the range of positive experiences and forms of life that might otherwise have existed. Let's call this unappealing prospect the \emph{Monoculture Problem}.\footnote{Thanks to Toby Ord for suggesting the term ``monoculture'' to us. The worry that the best feasible world according to variety-insensitive axiologies might be highly uniform is also discussed by \citet{obrien2024totalism}.}%
$^,$\footnote{There are various instrumental reasons for an advanced civilization to maintain some amount of variety in the world, even if it doesn't value variety intrinsically. But these considerations, in our view, go only a little way toward alleviating the Monoculture Problem.

First, resources and environments are heterogeneous, and what's optimal in one environment may not be optimal in another. The hedonically optimized version of Venus may look very different from the hedonically optimized version of Saturn. But a sufficiently advanced civilization could efficiently homogenize its environment, for instance by converting all usable matter into Matrioshka brains (vast computers housed in concentric Dyson spheres) around stars. (The energy required for such a project is trivial compared to the total lifetime energy output of a star, so the expenditure would be worthwhile for even small gains in the efficiency with which a star's energy is converted into value.)

Second, building and maintaining an ever-expanding intergalactic field of Matrioshka brains (or whatever infrastructure supports the monoculture of optimized minds) will probably require many intelligent beings with a range of skill sets and engaged in a range of activities. But this ``workforce'' may be quite small as a percentage of the population, and exhibit only a tiny fraction of the rich variety that such a civilization could achieve.

Finally,
many of the elements that contribute to good human lives (friendship, familial relationships, gameplay and other forms of competition, even simple conversation) seem to require interactions with others who are not exact duplicates of ourselves. This may be true of good lives in general, especially if the correct theory of welfare is non-hedonistic (e.g., a perfectionist or objective list theory). In this case, though, in place of a single optimal type of mind, it might turn out that there is an ``optimal community'' consisting of a relatively small number of individuals, and that the welfare-maximizing solution for an advanced civilization is to create endless identical copies of this small community---an outcome that is not much more intuitively appealing than Homogeneity.\label{fn:instrumentalConsiderations}}

Although present-day circumstances raise its salience, the idea that variety makes a difference to the value of the world is far from new. It has been championed by historical figures including \citeauthor{augustine426city} (426, 12.4--5), \citeauthor{aquinas1256sentences} (\citeyear{aquinas1256sentences}, I, d.\ 44, q.\ 1, a.\ 2, ad 6; \citeyear{aquinas1268summa}, I, q.\ 47, aa.\ 1--2),
and \citeauthor{leibniz1686discourse} (\citeyear{leibniz1686discourse}, \S 9; \citeyear{leibniz1697resume}, \S\S 12--13; \citeyear{leibniz1714monadology}, \S\S 57--58), and entertained more recently by \citet[pp.\ 70--71]{chisholm1986brentano}, \citet[\S 6]{lemos2010summation}, \citet{chappellMSvalue}, and \citet{kent2019replication}, among others. The past few years have seen a minor flurry of attention, including \citet{hong2024group}, \citet{livermore2024valuing}, \citet{baum2024intrinsic}, \citet{schwitzgebel2024repetition}, \citet{obrien2024totalism}, and \citet{kubala2026value}. There is also a longstanding and active literature in environmental ethics that focuses more specifically on the value of natural diversity, e.g.\ \citet{miller1982value}, \citet[pp.\ 730--32]{soule1985conservation}, \citet{naess1986basic}, \citet{norton1988preserve}, \citet[pp.\ 17--19]{rolston1988environmental}, \citet{bradley2001value}, \citet{mikkelson2011weighing}, \citet{boldt2013moral}, \citet{mcshane2016biodiversity}, and \citet{james2024rarity}. And there are closely related literatures on the significance of individuality, uniqueness, or irreplaceability for the value of individual lives \citep{mill1859liberty,kahane2024individuality,danaher2024digital} and the value of artifacts \citep{kagan1998rethinking,matthes2013history,bradford2023uniqueness}.

Despite this longstanding philosophical interest, however, there has been relatively little effort to spell out in any precise detail how variety contributes to the value of the world---for instance, to set out formal theories of value analogous to total utilitarianism, average utilitarianism, etc that are sensitive to variety.
(The most notable exception is \citet{hong2024group}, to be discussed in \S \ref{s:groupPrioritarianism}.) The main aim of this paper is to develop such a theory, which we call \textit{saturationism}. We will argue that this theory has some especially attractive features: for instance, it can escape the Repugnant Conclusion at surprisingly modest cost, and it avoids various drawbacks of other natural strategies for incorporating variety into formal axiology.

We will \textit{not} argue for the claim that variety has intrinsic evaluative significance, beyond pointing out its intuitive appeal.
And we don't regard those intuitions as sacrosanct, or even assert that they are correct. But we do think that the intuition that variety matters is widespread and compelling, and that its consequences deserve careful exploration.

Here's the plan: \S \ref{s:alternateViews} surveys three natural approaches to formalizing the value of variety, and points out their drawbacks. \S \ref{s:saturationism} sets out the saturationist proposal, explains how it captures our motivating intuitions about worlds like Variety and Homogeneity, and highlights some of its other core selling points.
\S \ref{s:objections} then considers several possible worries about saturationism, some of which turn out to highlight additional selling points of the approach or important choice points within it. \S \ref{s:paretoAndAnonymity} points out that saturationism violates some standard and \textit{prima facie} compelling axiological principles including Pareto and Anonymity, but argues that these violations are near-inevitable concomitants of caring about variety, and that saturationism satisfies appropriately restricted versions of the violated principles. \S\S \ref{s:repugnantconclusion}--\ref{s:mereadditionparadox} discuss how saturationism handles the Repugnant Conclusion and Mere Addition Paradox. \S \ref{s:negativevalue} considers perhaps the hardest problem for variety-sensitive axiologies, how to handle negative value.
\S \ref{s:conclusion} concludes with some speculations on connections between the value of variety and the metaphysics of persons.

\section{Ways of valuing variety}\label{s:alternateViews}

There are many forms that a variety-sensitive axiology could take.\footnote{Formally, there are many families of value function definable in the framework of types we'll introduce below that exhibit consistent patterns of attitudes toward variety---for instance, a strict preference for mixtures of equally good populations (strict convexity of the implied preference relation, in the language of economics), either in general or when the populations consist exclusively of good lives.}
Saturationism represents one of these possible forms. We don't, unfortunately, have a neat axiomatic argument that it's the best of all possible forms. But we will motivate it in two ways. The first motivation is conceptual: As we'll argue in the next section, saturationism reflects a natural explanation of what the evaluatively significant sort of variety consists in, and why it matters. The second motivation is that saturationism avoids various drawbacks of other, arguably simpler and more natural ways of valuing variety, including by satisfying certain compelling principles that those alternatives violate. In this section, therefore, we'll survey a few of these alternatives and their drawbacks, thereby building up a list of desiderata that our own proposal will satisfy.

\subsection{Setup}\label{s:setup1}

First, we'll need a bit of conceptual and formal setup. Our interest is in axiology, that is, in the agent-neutral value of possible worlds. As is standard in formal axiology, we'll assume that the value of a world supervenes on a set of discrete value-bearing entities, which we'll refer to as \emph{individuals}. The value of a world, in other words, depends only on which individuals exist and on some privileged set of facts about those individuals. The standard conceptual framework of distributive and population axiology assumes that the only evaluatively significant facts about individuals are their welfare levels. But to take cognizance of variety (or at least, any form of variety besides welfare inequality), an axiology must be sensitive to more fine-grained facts about individuals. To represent those facts, we will assume that each individual in a world exemplifies a \emph{type}. A type specifies all of an individual's evaluatively significant noncomparative properties at a given world. For instance, if individuals are temporally extended welfare subjects, then a type specifies everything that matters about how an individual's life goes.\footnote{The point of the restriction to ``noncomparative'' features is that we don't want a type to specify properties like \textit{uniqueness} or \textit{ordinariness}, which directly depend on what other types are exemplified (and how often) in the world as a whole.
On the other hand, types don't have to be restricted to \textit{intrinsic} properties. If any noncomparative extrinsic properties of an individual carry noninstrumental evaluative significance (e.g., which of her beliefs are \textit{true}), then types should specify those properties.}

Formally, we will assume an infinite set $\mathcal{I}$ of possible individuals, and a set $\mathcal{T}$ of possible types, which can be finite or infinite. A world $w$ can then be represented as a partial mapping from $\mathcal{I}$ to $\mathcal{T}$, specifying which individuals exist at world $w$ and what types they exemplify.
For a world $w$ and an individual $i$ existing at $w$, $w(i)$ denotes the type that $i$ exemplifies at $w$. We use $\operatorname{Pop}(w) = \{i \in \mathcal{I} : w(i) \in \mathcal{T} \}$ to denote the set of individuals that exist at $w$. We'll restrict our attention throughout the paper to worlds with finite populations.

Among the properties specified by a type is a \emph{welfare level}. We will assume that welfare is ratio-scale measurable, meaning that it can be represented by real numbers in a way that is unique up to multiplication by a positive scalar (i.e., up to a choice of unit) and that we can meaningfully add welfare levels together, average them, and multiply or divide them by real numbers. Let $v(t)$ denote the welfare level associated with type $t$.

We frame our discussion in terms of individuals and their welfare levels for the sake of concreteness, and to interface better with the existing literature in distributive and population axiology. But the formal framework, and all the views explored below, could easily be interpreted as applying to other kinds of value-bearing entities besides individual welfare subjects (e.g.\ natural objects, ecosystems, artifacts) and to other forms of noncomparative value besides welfare (e.g.\ aesthetic value). (We use ``noncomparative value'' as shorthand to refer to any kind or measure of value that is insensitive to similarity and difference between value-bearing entities. Our focus throughout the paper, apart from footnote \ref{fn:instrumentalConsiderations}, is exclusively on noninstrumental or ``final'' value, i.e., value that does not depend on a thing's uses or consequences---this qualification is usually left implicit.)

\subsection{Group prioritarianism}\label{s:groupPrioritarianism}

The only precisely worked out variety-sensitive axiology in the existing literature, to our knowledge, is \textit{group prioritarianism}, defended at length by \citet{hong2024group}.\footnote{A similar view is suggested by \citet{mikkelson2022abundance} in the context of environmental ethics, with biological species playing the role of groups. \citet{hurka1983value} could also be read as implicitly proposing a version of group prioritarianism where groups correspond to species.} In this axiology, each individual is assigned to a ``group'', a category much coarser-grained than a type, corresponding for instance to broad biological or social categories. We then aggregate welfare within groups by some function that grows sublinearly with respect to total welfare and/or population size and has a finite upper bound. (This could mean simply applying a concave and bounded transformation to total welfare, or something more sophisticated like a variable-value aggregation function.) The overall value of a world is given by the sum of these within-group aggregates. An important feature of Hong's proposal, however, is that in order to avoid group-level analogues of the Repugnant Conclusion, this procedure is used only to compare worlds that contain exactly the same groups, while worlds containing different groups are deemed to be evaluatively incomparable.

We see three defects in this view. First: If worlds with different groups are incomparable, then group prioritarianism doesn't capture the intuition that Variety is better than Homogeneity. It's pretty clear that, on any reasonable way of identifying groups, there are groups that exist in Variety that do not exist in Homogeneity. Moreover, it seems similarly clear that, if we don't already, we will soon have the power to influence which groups come into existence (e.g., which types of digital minds or genetically engineered species we choose to create). The view that any two worlds with different groups are incomparable therefore results in an unpalatable amount of incomparability in practice, and means that group prioritarianism will not systematically direct us to pursue a more varied world---such worlds will usually be incomparable with less varied alternatives.\footnote{It's worth noting that intuitions about variety are not as central a motivation for Hong as they are for us---he is at least equally motivated by considerations of intergroup fairness.}

This objection could be avoided, though, by switching to a ``totalist'' formulation of group prioritarianism, where any two worlds can be compared by summing the aggregate welfare of each group. Such a view could still avoid group-level analogues of the Repugnant Conclusion if there is a finite upper bound on the number of groups in a world.

A second objection that's harder to avoid is that group prioritarianism creates an extreme sort of nonseparability between positive and negative welfare. If an individual belongs to a group that's very large and very well off on average, then her welfare makes very little marginal difference to the overall value of the world. This seems plausible enough if, like most members of her group, she is well off. But it seems very implausible when we consider badly off individuals: Happiness can outweigh suffering, but the happiness of others should not make an individual's suffering matter less, regardless of whether the flourishing and suffering individuals belong to the same group.

But the strongest objection to group prioritarianism is a more basic conceptual objection: Group prioritarianism treats similarity and difference as categorical, when they are in fact matters of degree. Because it's sensitive only to which group each individual belongs to, it's both insensitive to degrees of difference within and between groups, and overly sensitive to very small differences at the boundaries between groups.\footnote{\citet{livermore2024valuing} makes some similar observations in his discussion of ``type-based'' diversity measures (p.\ 283).}

Here are two examples to illustrate this objection: First, suppose we are rewilding a tract of land, and face a choice (say, about which plants to introduce) that will affect which animal species can live there. We can make the land a suitable habitat either for Species A or for Species B, but not both. Both species are relatively rare, but Species A is rarer. On the other hand, Species A is very similar to other existing and very numerous species, while Species B is utterly unique, differing greatly from any other living species on Earth. Group prioritarianism will, counterintuitively, prefer to create a habitat for Species A, since its baseline population size and aggregate welfare are lower. (If you think that groups should correspond to coarser- or finer-grained biological taxa, then of course simply replace ``species'' in this example with the appropriate alternative.)

Second, suppose we can confer either a large benefit on individual $i$ or a small benefit on individual $j$. Suppose that $i$ and $j$ are \textit{extremely} qualitatively similar, but both on the borderline between two groups, with $i$ belonging to the more numerous group and $j$ to the less numerous group. Then, if the difference in size between the two groups is large enough, group prioritarianism will prefer the small benefit for $j$ over the large benefit for $i$. Indeed, since aggregate value within a group is bounded above, an arbitrarily small benefit to $j$ may be preferred to an arbitrarily large benefit to $i$, based on arbitrarily small differences between $i$ and $j$, if the difference in aggregate welfare between the two groups is large enough.
But it seems unreasonable to base such extreme partiality on such minuscule differences.

\subsection{Two-factor views}\label{s:twofactorviews}

Perhaps the most obvious way of incorporating variety into formal axiology is to simply include variety as a distinct term in one's value function, alongside another term representing welfare or other forms of noncomparative value. Call this the \textit{two-factor} approach.

Unlike group prioritarianism, two-factor axiologies can treat variety as a matter of degree. As a simple illustration, suppose that types can be arranged in a metric space, with distance representing degree of (evaluatively significant) difference. Then variety in a world $w$ can be quantified by any measure of statistical dispersion in that space---for instance, by the mean distance
between the types exemplified by each pair of individuals in $w$. Denote this $\operatorname{MD}(w)$. We could then adopt the value function $V(w) = \operatorname{Tot}(w) + \operatorname{MD}(w)|\operatorname{Pop}(w)|$, where $\operatorname{Tot}(w)$ denotes total welfare. ($\operatorname{MD}(w)$ is multiplied by population size so that the two terms scale similarly with population.) Call this view \textit{totalist two-factor varietarianism}.\footnote{Of course, many other two-factor axiologies are possible. $\operatorname{Tot}(w)$ could be replaced with any other standard welfarist value function, e.g.\ critical-level, prioritarian, averagist, etc. And the variety term could be replaced with a different measure of dispersion, or any of a plethora of other proposed diversity measures from ecology, economics, and other fields. Some of these measures are based solely on the prevalence of particular discrete types within a population, and hence would produce axiologies that, like group prioritarianism, are implausibly insensitive to degrees of difference. (Examples include ``richness''---a simple count of the groups present in a population---and the Simpson and Shannon diversity indices.)
Others, like the diversity functions proposed by \citet{weitzman1992diversity} and \citet{nehring2002theory}, are sensitive to degrees of difference, without requiring types to form a metric space.}

But this sort of axiology has some very counterintuitive consequences. For instance, it suggests that a world containing no positive welfare whatsoever (e.g., a world of only neutral experiences, or only mild pains) could have arbitrarily great positive value in virtue of its variety. We could avoid this problem by stipulating that the variety term only takes account of individuals with positive welfare. But this \textit{ad hoc} fix would not address the almost equally counterintuitive possibility that a world with \textit{arbitrarily little} positive welfare (e.g., only the very briefest or mildest pleasures) could have arbitrarily great value by way of variety.\footnote{Instead of or in addition to rewarding variety, a two-factor view could penalize uniformity. Then we'd get the opposite problem: A world containing only good things, or only the slightest bads, could be extremely bad overall in virtue of its uniformity. This seems at least equally counterintuitive.}

These consequences illustrate a general drawback of the two-factor approach: It untethers the value of variety too completely from noncomparative forms of value. What we intuitively value is not variety \textit{per se}, but variety in things that are already valuable independent of their variety.
And the importance of variety in those valuable things (how much difference their variety vs uniformity makes to the overall value of the world) depends on \textit{how much} noncomparative value they possess: The more something matters in itself, the more difference it makes to the world whether it is utterly unique or mere repetition. Rather than treating welfare and variety as separate terms, a plausible variety-sensitive axiology should treat their contributions to the overall value of the world as intimately related. We can't rule out that some two-factor axiology might achieve this, by choosing a measure of variety that's directly or indirectly sensitive to welfare. But we're not aware of any promising candidates.\footnote{Any axiology that can be represented by a real value function can be trivially stated in a two-factor form: Given a value function $V$, let $D(w) = V(w) - \operatorname{Tot}(w)$. Then $V$ can be rewritten in two-factor form as $\operatorname{Tot}(w) + D(w)$. What it takes for this to be a genuinely two-factor axiology of the sort we're interested in, though, is that $D$ constitutes, in some reasonable sense, a measure of overall variety.}

\subsection{Similarity discounting}\label{s:similarityDiscounting}

A third way to incorporate variety into formal axiology is \textit{similarity discounting}: discount an individual's welfare based on her similarity to other individuals. Like the two-factor approach, this is a general strategy that could take many forms: The discount factor could be calculated in various ways, and discounted welfare levels could be fed into various interpersonal aggregation functions, including any of the familiar value functions of formal axiology. But again, it's helpful to consider a simple, concrete version of the strategy. Perhaps the simplest is an axiology that assumes a numerical measure of similarity between types
with a range between 0 and 1, discounts each individual's welfare by her \textit{total} similarity to every individual in the world (herself included), and takes the sum of these discounted values as the overall value of the world.
Call this \textit{similarity-discounted totalism}.

This view has some appealing features, compared to group prioritarianism and the two-factor approach: It treats similarity and difference as matters of degree. And it ties the importance of variety to welfare: The greater someone's welfare, the more it matters how much that welfare is discounted.\footnote{The most plausible form of similarity-discounted totalism, we think, would identify the basic bearers of value (what we've been calling ``individuals'') with particular experiences or other ``welfare events'', rather than temporally extended welfare subjects. On this interpretation, the axiology also has a plausible route to satisfying the desideratum of separability between positive and negative welfare, by stipulating that similarity between a positive and a negative welfare event is always zero.}
In fact, we ourselves were initially attracted to this approach, and defended it in an ancestor of the present paper. But it has a significant drawback that ultimately led us to give it up: it runs afoul of even very weak ``mere addition'' principles. Consider the following two principles in particular:

\begin{description}
    \item[Pure Positive Addition] Adding an individual to the world whose life contains only welfare goods and no welfare bads, while leaving everything else unchanged, never makes the world worse.

    \item[Pure Negative Addition] Adding an individual to the world whose life contains only welfare bads and no welfare goods, while leaving everything else unchanged, never makes the world better.
\end{description}

On very mild assumptions, similarity-discounted totalism must violate both these principles: Adding an individual with positive welfare makes a \textit{pro tanto} positive contribution to the value of the world (that individual's discounted welfare), but also increases the discount factors applied to other individuals who may have greater positive welfare. And the latter effect will sometimes outweigh the former.\footnote{To see this, consider two types $t_1$ and $t_2$ with different positive welfare levels, and with nonzero mutual similarity. The value of a world that consists overwhelmingly of instances of a single type will, on similarity-discounted totalism, converge to a finite limit as the number of instances increases (the limit being the welfare of the type divided by its self-similarity, which could be, but doesn't have to be, represented as 1). Suppose that this limiting value is greater for $t_1$ than for $t_2$. Now consider a world containing many instances of $t_1$, with value greater than the limiting value for $t_2$. Suppose we start adding individuals of type $t_2$ to this world. In the limit, the value of the world will converge to the limiting value of a pure $t_2$ world.
So at some point, adding more $t_2$'s (each with positive welfare) must have a negative effect on the value of the world. Thanks to Teruji Thomas for this observation.} The same reasoning applies, \textit{mutatis mutandis}, to adding bad lives.

Mere addition principles aren't sacrosanct, and the standard ``positive'' principle in particular is often given up for the sake of avoiding the Repugnant Conclusion (a point we'll return to in \S \ref{s:mereadditionparadox}). But we find the ``pure'' versions of these principles quite compelling, especially Pure Negative Addition: It seems perverse that adding something to the world that is in itself purely bad could ever make the world better. These principles can also be seen as a useful sharpening of the idea that the evaluative significance of variety is closely tied to noncomparative value: Considerations of variety should not reverse the sign of value, such that good things affect the value of the world negatively or bad things affect it positively.

\subsection{Desiderata}\label{s:desiderata}

We don't regard any of the objections we've raised in this section as decisive, and we think that all three families of axiology described above deserve further exploration. But their drawbacks are significant enough to motivate a search for other possibilities.

These drawbacks can be summed up as a list of desiderata that we would like a variety-sensitive axiology to meet:

\begin{description}
    \item[Gradability] Similarity and difference come in degrees, and differences of degree are evaluatively significant. This doesn't mean that similarity/difference must be measurable on simple, one-dimensional scales. (On the saturationist view, they won't be.) But our axiology should be sensitive to gradations beyond a binary ``same or different''.

   \item[Proportionality] The importance of variety scales with noncomparative value. For instance, a world that contains only a few trivial goods or bads can have only modest value, no matter how varied or homogeneous it might be. And a life that contains only a few trivial goods or bads can make only a small difference to the value of the world, no matter how unique or ordinary it might be.

   \item[Pure Addition] Adding a purely good life can't make the world worse, and adding a purely bad life can't make the world better.

    \item[Positive-Negative Separability] The marginal value of good things doesn't depend on what bad things there are in the world, and the marginal value of bads likewise doesn't depend on what goods there are. More particularly, adding goods to the world doesn't make bads matter less, and vice versa.
\end{description}

None of the axiologies we've surveyed meet all four of these desiderata. In the next section, we'll develop one that does.

\section{Saturationism}\label{s:saturationism}

We'll lay out the saturation view in three stages: \S \ref{s:saturationism-informal} will give an informal presentation, emphasizing conceptual motivations. \S \ref{s:saturationism-formal} will formalize the key concepts and state the view officially in terms of its value function. Finally, \S \ref{s:sellingPoints} will describe its main selling points: the ability to capture our intuitions about cases like Variety vs Homogeneity, while avoiding the various pitfalls encountered in the last section.

\subsection{The core idea}\label{s:saturationism-informal}

What sort of variety is evaluatively significant, and what makes it significant? Saturationism starts from a particular, simple answer to these questions: There are many different ways for things to be good or bad---many distinct good-making and bad-making properties that a value-bearing entity can possess. And each of these forms of value has diminishing marginal impact on the overall value of the world: the world can become ``saturated'' with any given form of value or disvalue.

Elaborating this idea in the framework of individuals, types, and welfare: A type specifies all of an individual's evaluatively significant properties---the welfare-enhancing properties that make her life better and the welfare-detracting properties that make her life worse. These properties can be more or less fine-grained. Coarser-grained properties of a life that might contribute to its welfare include, for instance, the overall quantities of pleasure and pain and balance of satisfied versus unsatisfied desires that it involves. Finer-grained properties might specify particular kinds of pleasure, pain, desire, knowledge, achievement, loss, and so on. For concision, we can refer to welfare-enhancing properties of lives as \textit{(welfare) goods} and welfare-detracting properties as \textit{(welfare) bads}.

Evaluatively significant \textit{similarity} between types, on the saturation view, is a matter of \textit{overlap} in their respective goods and bads. Two types that are imperfectly similar will share some but not all of their evaluatively significant properties, perhaps involving different fine-grained variants of the same coarse-grained property. For instance, one individual who tastes an ice cream cone and another who tastes a sautéed mushroom have both \textit{experienced gustatory pleasures}, but one has had a \textit{sweet} experience and the other a \textit{savory} experience. Andrew Wiles (who proved Fermat's Last Theorem) and Alex Honnold (who free-soloed El Capitan) have both \textit{realized great achievements} (and their achievements share some more specific properties, like \textit{requiring great dedication} and \textit{not having been done before}), but one is an \textit{intellectual achievement} and the other an \textit{athletic achievement}. In general, a pair of types/lives that are highly dissimilar might share only a few coarse-grained goods and bads (like \textit{involving pleasure} and \textit{involving pain}), while two that are highly similar might share many fine-grained properties. A life that realizes highly distinctive goods (unique experiences, achievements, etc) contributes more to the overall goodness of the world than a life that is a near-duplicate of many existing lives, because the forms of value that the latter life exhibits are already ``saturated''---that is, they have reached a point of significantly diminished returns.

This idea can be visualized by picturing the space of possible goods and bads as a vast, colorful landscape. Each individual's life illuminates some region or regions of that landscape, depending on her type, like a small light shining on it from above. More lights mean more illumination. But the landscape as a whole can only get so bright, and as more light is directed toward a particular patch, its illumination approaches an upper limit. In a more varied world, the same quantity of light is spread over a wider region of the landscape, illuminating it more fully. The overall value of the world, in this metaphor, corresponds to the overall illumination of the ``positive'' part of the landscape, minus the overall illumination of the ``negative'' part.

\subsection{Formal statement}\label{s:saturationism-formal}

To express this picture precisely, we need to extend the formal framework from \S \ref{s:setup1}. Let $\mathcal{P}$ be the set of evaluatively significant properties, which can be partitioned into goods (positive or welfare-enhancing properties) $\mathcal{P}^+$ and bads (negative or welfare-detracting properties) $\mathcal{P}^-$. We assume that these properties come in degrees that are ratio-scale measurable, so that amounts of a given good or bad
can be meaningfully added together. Each type $t$ has an associated \textit{intensity function} $I_t : \mathcal{P} \to \mathbb{R}_+$ that specifies the degree to which an individual of type $t$ instantiates each property in $\mathcal{P}$. We will refer to the set of properties on which $I_t$ is nonzero (that is, the properties that $t$ realizes to some degree) as the \textit{footprint} of $t$.

We will assume that an individual's overall welfare is determined additively by the goods and bads in her life. The scales on which different properties are measured can then be normalized
so that the welfare associated with a type is simply the sum of degrees of positive properties minus degrees of negative properties. That is, $v(t) = \sum_{p \in \mathcal{P}^+} I_t(p) - \sum_{p \in \mathcal{P}^-} I_t(p)$.\footnote{This doesn't amount to assuming that the properties themselves are commensurable, just that they each \textit{contribute} at a fixed rate to a single quantity, namely welfare. By analogy, crude oil and legal counsel are incommensurable quantities (it makes no sense to say that \textit{a barrel of crude oil is more than an hour of legal counsel}), but if each has a market price, then a quantity of crude oil and a quantity of legal counsel can each be represented in terms of their dollar values, and those dollar values can be added together.}

Let $\operatorname{Tot}_i(w)$ represent the total amount of property $p_i$ in world $w$. Formally: $\operatorname{Tot}_i(w) = \sum_{j \in \operatorname{Pop}(w)} I_{w(j)}(p_i)$.

Each property $p_i$ has an associated \textit{value potential} $l_i$, representing the upper bound on how much value or disvalue $p_i$ can contribute to the world. This could be the same for all properties, but it's not obvious that it should be. For instance, it seems intuitive that broad goods like pleasure have greater value potential than their fine-grained variants, like extremely specific forms of gustatory pleasure.

Finally, the key ingredient of saturationism is the \textit{saturation function}. This function, denoted $\operatorname{Sat}$, takes as arguments a quantity of property $p_i$ and its value potential $l_i$. We require that, for all $l_i$, $\operatorname{Sat}(x_i,l_i)$ is strictly increasing and strictly concave in $x_i$, converging to an upper bound of $l_i$,
with $\operatorname{Sat}(0,l_i) = 0$, and a first derivative that converges to 1 as $x_i$ goes to 0 (that is, $\lim_{x_i \to 0^+} \partial_{x_i} \operatorname{Sat}(x_i,l_i) = 1$). The last constraint means that, when a valuable property is rare, its contribution to the value of the world is proportionate or approximately proportionate to its contribution to individual welfare. Various functions satisfy these constraints: for instance, $l_i\left(1 - e^{-x_i/l_i}\right)$ or $\dfrac{l_i x_i}{l_i + x_i}$. But we won't assume a particular functional form.

Saturationism then consists in the following claim:

\begin{description}
    \item[Saturationism] The overall value of a world is measured by the total saturation of positive properties minus the total saturation of negative properties: $$
    V(w) = \sum_{p_i \in \mathcal{P}^+} \operatorname{Sat}(\operatorname{Tot}_i(w),l_i) - \sum_{p_i \in \mathcal{P}^-} \operatorname{Sat}(\operatorname{Tot}_i(w),l_i)$$
\end{description}
In other words: To determine how good some possible world would be, take the total quantities of each good and bad in that world, apply the corresponding transformations to those sums, then sum the transformed values, with positive sign for goods and negative sign for bads.

\subsection{Selling points}\label{s:sellingPoints}

The most important feature of the saturation view, for present purposes, is that it can rank worlds like Variety ahead of worlds like Homogeneity, reflecting the axiological significance of variety. Homogeneity has a greater sum of welfare goods, but Variety spreads its riches more widely over the landscape of goods, so that diminishing marginal value bites less hard.

Intuitively, though, we'd like our axiology not just to be sensitive to variety, but to have a property we might call \textit{monoculture resistance}: A sufficiently good world---a varied utopia, like Variety---should be better than \textit{any} world in which only a single type is instantiated. Saturationism is monoculture-resistant in this sense if
\begin{enumerate}[label=(\arabic*)]
    \item there is a finite upper bound on the total value potential of the positive properties instantiated by any one type,
    \item which is not an upper bound on the value of worlds in general.
\end{enumerate}

Condition (1) follows automatically if there are only finitely many positive properties, or if the total value potential of all positive properties is finite. And it does seem plausible to us that there are only finitely many distinct ways of being good. (The difficulty of making an exhaustive list provides only weak evidence of infinitude.) A requirement that total value potential be finite could also be motivated by the desire for a bounded value function, which would have the advantage of allowing us to rank uncertain prospects by their expected values without counterintuitive ``fanaticism'' about tiny probabilities of extreme outcomes.\footnote{``Fanaticism'' in this context is roughly the proposition that arbitrarily small probabilities or differences in probability can carry arbitrarily great weight in the comparison of uncertain alternatives, when the stakes are high enough. For recent discussions, see \citet{wilkinson2022defense}, \citet{russell2023two}, \citet{beckstead2024paradox}, and \citet{tarsney2026small}.} But even if the total value potential of all positive properties is infinite, there could still be a finite limit on how much of this space any one life can explore. Such limits could result, for instance, from separate limits on the scale/complexity of a single mind at any one time, and on the amount of change over time compatible with personal persistence (i.e., with remaining the same individual).

Condition (2) can be motivated by the thought that certain goods are incompatible within a single life. Intuitively, for instance, a life of relentless dedication to a single grand project and a life of freewheeling spontaneity each realize distinctive goods that no one life can realize together. More speculatively, perhaps certain goods are exclusive to certain broad kinds of beings (e.g.\ some to biological minds and others to digital minds), where every individual belongs essentially to one and only one kind.
If there are sets of mutually incompatible goods, then any monoculture must be missing at least one good from each set. Given some modest auxiliary assumptions, this means we can create a world better than any monoculture simply by starting from a monoculture that is very close to the upper bound on the value of monocultures, and adding lives that exemplify one of those missing goods.
More strongly, if most goods (weighted by value potential) are exclusive to particular kinds of beings or kinds of lives, then the footprint of any one type might cover only a small portion of the landscape of possible goods.

Neither of the above conditions is unassailable. But if either is rejected, saturationism is vulnerable to only a relatively palatable form of monoculture: If a single life \textit{can} exemplify every possible good, or come arbitrarily close to doing so, or exemplify an arbitrarily wide range of goods with arbitrarily great value potential, it doesn't seem entirely counterintuitive that filling the universe with identical copies of \textit{that} sort of life could yield a world as good as any other. In this sort of ``monoculture'', all the variety we could ever want would be realized \textit{within} each individual life.

So saturationism goes at least a long way toward satisfying our initial intuitions about the evaluative significance of variety. But in addition, it does so in a way that satisfies the four desiderata identified in the last section:

\begin{itemize}
    \item \textbf{Gradability:} Saturationism treats similarity as a matter of degree---the degree to which two types overlap in their positively or negatively valuable properties.
    \item \textbf{Proportionality:} The saturation function effectively imposes a discount on common goods and bads, and the effect of that discount is proportionate to the amount of noncomparative value being discounted.
    For instance, the greater the welfare value of some pleasant experience, the more difference it makes to the value of the world whether that pleasure is unique or common. A minuscule pleasure can make only a minuscule difference to the value of the world, however unique it might be.
    \item \textbf{Pure Addition:} Adding a purely good life (a life with only goods and no bads) always makes the world better, and adding a purely bad life (a life with only bads and no goods) always makes the world worse.\footnote{Saturationism doesn't satisfy the standard, ``impure'' mere addition principles, which assert that adding a good (resp.\ bad) life never makes the world worse (resp.\ better). It may be, for instance, that a life contains more goods than bads, but the goods it involves are already highly saturated in the world as a whole while the bads are not, so that the addition of these goods and bads makes the world worse on balance. We're not too bothered by this implication: The distinctive, compelling intuition behind mere addition principles is that adding something good to the world, while leaving everything else unchanged, should make things better and not worse (and vice versa for bads). But standard mere addition principles involve the much stronger claim that goods and bads within a life carry the same relative weights in their contributions to the overall value of the world as in their contributions to individual welfare. One reason for accepting this stronger claim might be the Paretian, ``individualist'' thought that a change that is good on balance for one person and bad for no one must be good overall. But variety-sensitive axiologies are more or less committed to rejecting this sort of individualism, as we'll discuss in \S \ref{s:paretoAndAnonymity}.}
    \item \textbf{Positive-Negative Separability:} Because the saturationist value function is additive across properties, the degrees to which positive properties are instantiated in the world do not affect the marginal disvalue of negative properties, and vice versa.
\end{itemize}

\section{Objections and choice points}\label{s:objections}

This section will consider several potential worries about saturationism. Some of these worries will turn out to highlight additional selling points of the view; some will highlight internal choice points, where different assumptions about the spaces of positive and negative properties yield versions of saturationism with distinct advantages and disadvantages; and some will highlight inescapable costs that any version of saturationism, or any variety-sensitive axiology whatsoever, must bear.

\subsection{Pareto, Anonymity, and Separability}
\label{s:paretoAndAnonymity}

The conclusion that Homogeneity is better than Variety, which we've been trying to avoid, follows from three intuitively compelling and widely accepted principles:

\begin{description}
    \item[Pareto] If (i) the same individuals exist in $w_1$ and $w_2$, (ii) every individual is at least as well off in $w_1$ as in $w_2$, and (iii) at least one individual is better off in $w_1$, then $w_1$ is better than $w_2$.

    \item[Anonymity] If, for every welfare level, $w_1$ and $w_2$ contain the same number of individuals at that level, then $w_1$ and $w_2$ are equally good.

    \item[Transitivity] If $w_1$ is at least as good as $w_2$, and $w_2$ is at least as good as $w_3$, then $w_1$ is at least as good as $w_3$.
\end{description}
The reasoning is simple: By Anonymity, Homogeneity is exactly as good as a world that contains the same individuals as Variety, but all at the uniform high welfare level of Homogeneity. By Pareto, that world is better than Variety. By Transitivity, it then follows that Homogeneity itself is better than Variety.

So any axiology that prefers Variety to Homogeneity must reject at least one of these principles. But more than that, there's intuitive reason to expect that caring about variety will result in violations of \textit{both} Pareto and Anonymity. If variety matters, then making people's lives slightly better but much more uniform should sometimes make things worse, contra Pareto. And making someone's life more or less similar to others can make things better or worse even if it has no overall effect on her welfare, contra Anonymity.

Saturationism conforms to this expectation, violating both Pareto and Anonymity. This may seem like (and at least in the case of Pareto, may really be!) a significant drawback of the view. But we think it is more or less the price to be paid for valuing variety. And if variety is an impersonal value, distinct from (though interacting with) individual welfare, then failures of Pareto and Anonymity seem perfectly intuitive. By analogy, suppose that natural beauty has impersonal value. Then it's no surprise that a world that Pareto dominates another in terms of welfare can be worse overall, if it has less natural beauty, or that two worlds with the same numbers of individuals at each welfare level can be unequal in overall value, if they're unequal in natural beauty.

What we should hope to be true, on an axiology that cares about considerations other than welfare, are restricted versions of Pareto and Anonymity that exclude cases where those other considerations trade off with welfare. And happily, saturationism does satisfy such restricted principles. In the case of Anonymity, the required restriction is straightforward:

\begin{description}
    \item[Type Anonymity] If, for every \textit{type}, $w_1$ and $w_2$ contain the same number of individuals \textit{of that type}, then $w_1$ and $w_2$ are equally good.
\end{description}
Although weaker than Anonymity, this principle fully captures the ideal of impartiality that Anonymity is meant to express. Saturationism doesn't care \textit{who} gets what welfare level---it weighs the interests of one possible individual no more, less, or differently than those of another---though it does care about \textit{how} those welfare levels are realized, i.e., whether they're realized in a more varied or more homogeneous set of types.

Saturationism also satisfies a restricted version of Pareto, though here the required restriction is more significant:

\begin{description}

    \item[Pure Pareto] If (i) the same individuals exist in $w_1$ and $w_2$, (ii) every individual is at least as well off in $w_1$ as in $w_2$ \textit{in each respect}, meaning that they have no less of each good and no more of each bad, and (iii) at least one individual is better off in $w_1$, then $w_1$ is better than $w_2$.

\end{description}
In other words: Making someone better off in one respect \textit{without making her worse off in another respect} is always an improvement to the world as a whole. When a benefit is accompanied by a harm, on the other hand, the benefit may outweigh the harm from the point of view of the individual but not from the point of view of the universe (or vice versa), contra unrestricted Pareto.

Pure Pareto doesn't fully capture the individual-welfarist spirit of Pareto: It allows that making someone better off can sometimes make things worse overall. But that's to be expected, on a theory that cares about considerations other than welfare. A change that's on-balance good for an individual can be bad for the world if, for instance, it replaces a unique good in that individual's life with a more ordinary good with which the world is already replete. Pure Pareto reflects a more modest form of individualism, to the effect that $w_1$ can only be better than $w_2$ if \textit{there's something to be said in favor} of $w_1$ from the perspective of at least one individual; and that if there's something to be said in favor of $w_1$ from some individual's perspective, and nothing to be said in favor of $w_2$ from any individual's perspective, then $w_1$ is guaranteed to be better.

Another appealing principle, related to Pareto, that saturationism violates is \textit{Separability}. Separability says, roughly, that if worlds $w_1$ and $w_2$ share an identical subpopulation,
then this subpopulation can be ignored in comparing the two worlds: which world is better depends only on their non-shared components. A bit more precisely, for two worlds $w$ and $w'$ with disjoint populations, let $w + w'$ denote the ``combined'' world containing exactly the individuals who exist at either $w$ or $w'$, each exemplifying the same type as in $w$/$w'$. Then Separability asserts:

\begin{description}
    \item[Separability] For any worlds $w_1$, $w_2$, $w_3$ with $\operatorname{Pop}(w_1)$ and $\operatorname{Pop}(w_2)$ each disjoint from $\operatorname{Pop}(w_3)$, $w_1 + w_3$ is at least as good as $w_2 + w_3$ if and only if $w_1$ is at least as good as $w_2$.
\end{description}

This axiom is violated by any axiology that cares about relational or holistic features of a population, like welfare equality. And so, as with Pareto and Anonymity, it stands to reason that axiologies concerned with variety (another holistic feature) will be non-separable.

Also like Pareto and Anonymity, we can find a restricted version of Separability that saturationism satisfies, though here the added condition looks quite restrictive:

\begin{description}
    \item[Disjoint-Footprint Separability] For any worlds $w_1$, $w_2$, $w_3$ with $\operatorname{Pop}(w_1)$ and $\operatorname{Pop}(w_2)$ each disjoint from $\operatorname{Pop}(w_3)$, \textit{and with the combined footprints of all types in $w_1$ and $w_2$ each disjoint from the combined footprint of all types in $w_3$}, $w_1 + w_3$ is at least as good as $w_2 + w_3$ if and only if $w_1$ is at least as good as $w_2$.
\end{description}

If each type has a relatively small footprint, illuminating only a tiny region in the space of valuable properties, then the non-overlap condition in Disjoint-Footprint Separability might often be satisfied. This would seem to require that all value potential resides in relatively fine-grained properties, meaning that coarse-grained properties like \textit{experiencing pleasure} have no welfare value over and above that of their fine-grained variants.\footnote{The nonseparability of saturationism can also be contained by setting the value potentials of properties high, and choosing a saturation function that is linear or nearly linear up to some substantial fraction of a property's value potential. This version of saturationism would closely approximate total utilitarianism for small worlds, revealing its concern for variety only in large worlds.}

There is one way for saturationism---or at any rate, an axiology extensionally equivalent to saturationism---to satisfy unrestricted Pareto and Anonymity: We could view variety not as an impersonal consideration that trades off with individual welfare, but as reflecting the role of some feature like \textit{uniqueness}, \textit{distinctiveness}, or \textit{individuality} in \textit{determining} individual welfare. That is, one might hold that the distinctiveness of an individual's life, or of the particular experiences, accomplishments, etc that it contains, is one of the factors that determines her welfare.\footnote{\citet{kahane2024individuality} takes this view. His central thesis is that  ``individuality, understood in terms of our differences from others, is itself an intrinsic personal good'' (p.\ 364). And he argues that the impersonal value of diversity should be downstream of the personal value of individuality, in such a way that diversity considerations don't result in Pareto violations (pp.\ 371--72).} A variety-sensitive axiology would then just be an ordinary axiology, combined with an individuality-sensitive theory of welfare. Following this path, we could construe saturationism simply as total utilitarianism, combined with the claim that a given kind of welfare good or bad contributes less to welfare when it is more saturated in the universe as a whole.\footnote{We would need to decide on some way of extracting individual welfare from the saturationist value function. A natural option is to divide the value contributed to the world by a given property (the value of its saturation function) among individuals in proportion to the intensity they contribute to that property.} The basic departure from ordinary totalism would be that an individual's welfare depends noninstrumentally on what other individuals exist and how their lives go. Despite its ability to satisfy unrestricted Pareto and other welfarist principles, we find this construal of saturationism less plausible than the impersonal interpretation we've presented thus far. So although the possibility merits further exploration, we won't pursue it here.

\subsection{The Repugnant Conclusion}
\label{s:repugnantconclusion}

The Repugnant Conclusion is the counterintuitive implication of various population axiologies, including standard total utilitarianism, that a world in which each individual life is just barely worth living can be arbitrarily good, if its population is large enough.

\begin{description}
    \item[Repugnant Conclusion] For any world $w_a$ (no matter how good) and any positive welfare level $\varepsilon$ (no matter how small), there is a world $w_z$ better than $w_a$ in which every individual's welfare is less than $\varepsilon$.
\end{description}

Since its introduction by \citet{parfit1984reasons},
avoiding the Repugnant Conclusion has been a central (though much debated) desideratum of population axiology. But satisfying this desideratum has proven difficult because, as Parfit also pointed out, the Repugnant Conclusion can be derived from a small set of plausible principles.

The central principle that leads to the Repugnant Conclusion in Parfit's presentation is the ``mere addition'' principle that adding a good life makes the world better. The reasoning that leads from this principle to the Repugnant Conclusion (which we'll describe shortly) can equally well start from the weaker principle of Pure Addition which, as we've emphasized, saturationism satisfies.

Is saturationism therefore on the hook for the Repugnant Conclusion? We'll argue that it's not: Despite endorsing Pure Addition, saturationism has a plausible route to avoiding the Repugnant Conclusion. Moreover, as we'll argue in the next subsection, this route carries a surprisingly light cost, compared to other repugnance-avoidance strategies.

In informal presentations of the Repugnant Conclusion, the ``repugnant'' world $w_z$ is often depicted as drab and homogeneous. For instance, \citet{parfit1986overpopulation} famously imagines a world in which the only pleasures are listening to muzak and eating potatoes. Partly for this reason, several commentators \citep[e.g.][]{chappellMSvalue,kent2019replication,livermore2024valuing} have suggested that concern for variety can help us to avoid the Repugnant Conclusion. And saturationism does indeed have a relatively easy time avoiding this version of the Repugnant Conclusion: Insofar as it satisfies monoculture resistance (as discussed in \S \ref{s:sellingPoints}), there will \textit{a fortiori} be some worlds that are better than any \textit{homogeneous} world of lives barely worth living. Moreover, even if there is some possible life that realizes such a wide range of goods that a monoculture of those lives could be as good as any utopia, it seems likely that such lives would be far above any ``barely worth living'' threshold.

But we would like to avoid the Repugnant Conclusion more generally, including versions in which $w_z$ contains as wide a variety of goods as is compatible with each individual life being barely worth living. Saturationism achieves this if three conditions are met:
\begin{description}
    \item[Low-Welfare Confinement] There are one or more welfare goods that are only possible in a life that has at least some minimum quantity of \textit{total} welfare goods. Formally: There is a positive property $p_i$ and $\delta > 0$ such that, for any type $t$, either $I_t(p_i) = 0$ or $\sum_{p_j \in \mathcal{P}^+} I_t(p_j) \geq \delta$.
    \item[Z-Boundedness] For some welfare level $\varepsilon > 0$, the total value potential of all positive properties instantiated by types with welfare less than $\varepsilon$ is finite.
    \item[Non-Triviality of Bads] For any non-zero quantity of welfare bads $B$, there is some nonzero quantity of disvalue $D$ such that any world with at least $B$ total welfare bads has at least $D$ total disvalue from those bads. Formally: For any $B > 0$ there is a $D > 0$ such that for any $w$, if $\sum_{p_i \in \mathcal{P}^-} \operatorname{Tot}_i(w) \geq B$, then $\sum_{p_i \in \mathcal{P}^-} \operatorname{Sat}(\operatorname{Tot}_i(w),l_i) \geq D$.
\end{description}

There are two ways that Low-Welfare Confinement could be true. First, there might be some welfare goods that cannot be realized in arbitrarily small increments. Plausible examples include love and achievement:
the distinctive contributions that these goods make to welfare, one might think, are not supplied in any degree by mere mild affections or trivial successes, but appear only when certain minimum thresholds have been crossed (e.g.\ of mutual concern and regard in the case of love, difficulty and worthwhileness in the case of achievement).
The second possibility is that some goods, although they themselves come in arbitrarily small increments, are only possible in a life that contains a sufficient quantity of \textit{other} goods. Rational contentment or satisfaction, for instance, might be a good that you can enjoy only if your life contains enough of other good things (pleasures, achievements, etc) to justify it.

Z-Boundedness is closely analogous to the first condition for monoculture resistance in \S \ref{s:sellingPoints}. Here, instead of any one type, it is the set of types with welfare less than $\varepsilon$ whose total value potential must be bounded. We won't say anything more in defense of this condition here, besides reiterating the appeal of the stronger claim that the total value potential of \textit{all} positive properties is finite.

Non-Triviality of Bads is needed to rule out the possibility that the welfare bads in a world could be sufficiently serious to make otherwise good lives barely worth living, while having arbitrarily little impact on the overall value of the world. For example, it rules out an infinite sequence of welfare bads whose value potentials converge to zero, and such that each bad in the sequence could be realized in the absence of any other bads. This assumption seems extremely plausible, and we can't think of any reason to doubt it.

How do these conditions suffice to avoid the Repugnant Conclusion? Here's an informal argument: Z-Boundedness implies that there is a finite upper bound $L$ on the value of any world in which every individual has welfare less than $\varepsilon$. Consider such a world, $w_z$, with overall value very close to $L$. There are two possibilities: First, the lives in $w_z$ may be ``purely good'', containing welfare goods but no welfare bads. In that case, by Low-Welfare Confinement, there are certain goods that must be missing from the world. By adding lives that contain those goods, we could create a world with value greater than $L$, i.e., better than any world consisting entirely of lives barely worth living. The second possibility is that (some or all of) the lives in $w_z$ are barely worth living, not because they are impoverished in welfare goods, but because their goods only slightly exceed their bads. (In discussions of the Repugnant Conclusion, these are sometimes described as ``roller coaster lives''.) In this case, we could create a world with value greater than $L$ by simply removing the bads from these lives. (Non-Triviality of Bads guarantees this possibility.) Again, the resulting world would be better than any world
of lives barely worth living.\footnote{Here's a more formal statement of the argument: Let $p_i$ be a good of the sort described by Low-Welfare Confinement, which can only appear in a life with a minimum quantity $\delta$ of welfare goods. Let $l_i$ be the value potential of $p_i$. Let $\mu$ be the minimum quantity of disvalue in a world with at least $\frac{\delta}{2}$ total welfare bads, as per Non-Triviality of Bads. Then choose an $\varepsilon$ greater than 0, less than $\mu$, $\frac{\delta}{2}$, and $l_i$, and small enough that Z-Boundedness holds. (If Z-Boundedness holds for any positive welfare level, then it holds for all lower positive levels.) Call a world in which every individual has welfare less than $\varepsilon$ a \emph{sub-$\varepsilon$ world}.  Our goal will be to find a world that is better than any sub-$\varepsilon$ world.

By Z-Boundedness, there is a least upper bound $L$ on the value of sub-$\varepsilon$ worlds. Now, consider a sub-$\varepsilon$ world $w_z$ with value greater than $L - \varepsilon$. There are two possibilities: (i) $\operatorname{Tot}_i(w_z) = 0$: In this case, we can find a world with value greater than $L$ by simply adding individuals with purely good lives that include the good $p_i$. (Since the value potential of $p_i$ is greater than $\varepsilon$, these additions will eventually bring the value of the world above $L$.) (ii) $\operatorname{Tot}_i(w_z) > 0$: In this case, some lives in $w_z$ must contain bads of magnitude at least $\frac{\delta}{2}$, to reduce their overall welfare to a level below $\frac{\delta}{2}$ despite the presence of good $p_i$, which implies a minimum quantity $\delta$ of welfare goods. Then we can construct a world with value greater than $L$ by removing the bads from $w_z$, since those bads must be contributing at least $\mu > \varepsilon$ disvalue to $w_z$.

This argument relies implicitly on some domain-richness or independence assumptions: in particular, that purely good lives with good $p_i$ are possible (i.e., that $p_i$ does not depend on the presence of bads in a life), and that we can add lives of this sort to $w_z$, or remove bads from existing lives, while leaving everything else unchanged. Plausible arguments could be made for qualifying these assumptions (for instance, perhaps the good of dedication to a life project necessarily entails the bad of at-least-occasional unpleasant levels of exertion or self-discipline). But we doubt that plausible qualifications would change the bottom line with respect to the Repugnant Conclusion.}

As with the argument for monoculture resistance, we don't regard the required conditions here as unassailable. But they are at least plausible, and the fact that they let us avoid the Repugnant Conclusion may itself be an additional reason to accept them. So, despite embracing Pure Addition, the saturationist is not forced to bite the bullet on repugnance.

\subsection{The Mere Addition Paradox and Nonantiegalitarianism}\label{s:mereadditionparadox}

But just as satisfaction of mere addition principles is not an unmitigated blessing, neither is avoidance of the Repugnant Conclusion.
As we alluded to above, there are various formal arguments that derive the Repugnant Conclusion from \textit{prima facie} plausible premises---or equivalently, impossibility results showing the incompatibility of a list of plausible principles that include avoidance of the Repugnant Conclusion. These results suggest that any axiology that avoids repugnance must be paying a significant intuitive price somewhere else. The simplest and best-known of these results is the Mere Addition Paradox, introduced along with the Repugnant Conclusion by \citet{parfit1984reasons}, with various subsequent precisifications and refinements.\footnote{Several other well-known impossibility results involving the Repugnant Conclusion or related undesiderata are due to Gustaf Arrhenius \citep[e.g.][]{arrhenius2000impossibility,arrhenius2011impossibility}.}

Following roughly the well-known presentation in \citet{ng1989future}, the Mere Addition Paradox is the observation that the Repugnant Conclusion is entailed by the following two principles together with Transitivity:

\begin{description}
    \item[Mere Addition] If $w_1$ and $w_2$ are identical except that one individual with positive welfare exists at $w_1$ who doesn't exist at $w_2$, then $w_1$ is at least as good as $w_2$.
    \item[Nonantiegalitarianism]  If the same number of individuals exist in $w_1$ and $w_2$, and $w_1$ has more total welfare than $w_2$ plus perfect welfare equality, then $w_1$ is better than $w_2$.
\end{description}

Pure Addition can substitute for Mere Addition in this result. Since saturationism satisfies Pure Addition and Transitivity, and can avoid the Repugnant Conclusion, we should then suspect that it violates Nonantiegalitarianism---as in fact it does. In same-number comparisons, saturationism will sometimes disprefer a perfectly equal world with greater total welfare.

But we don't think this is as bad as it sounds.
In the standard framework of formal axiology, without types, Nonantiegalitarianism is aptly named: The only reason articulable in that framework why one might prefer $w_2$ to $w_1$ is an aversion to equality. But in our framework, violating Nonantiegalitarianism need not reflect equality aversion, and saturationism is not in any sense equality-averse. When a world like $w_2$ is preferred to a world like $w_1$, it's not because it's less equal (indeed, violations can arise even when $w_2$ is perfectly equal), but because the worlds differ with respect to variety.

One demonstration of saturationism's \textit{bona fides} in this respect is that it satisfies a restricted version of the Pigou--Dalton principle that is standardly used to characterize non-aversion to equality:

\begin{description}
    \item[Pure Pigou--Dalton] An inequality-reducing, lossless transfer of some particular good or bad (transferring a good from a better-off to a worse-off individual, or a bad from a worse-off to a better-off individual) does not make the world worse.
\end{description}

The restriction here is analogous to the restriction we placed on Pareto: excluding situations that involve \textit{tradeoffs} between different goods or bads, where considerations of variety may come into play. Pigou--Dalton is satisfied as long as we are \textit{simply} transferring a good from one individual to another, and not simultaneously shifting the basis of an individual's welfare from one good to another. When such a shift does occur, saturationism will sometimes prefer the more equal world and sometimes the less equal world, but not because of any attitude toward equality \textit{per se}.

The upshot is that saturationism not only can avoid the Repugnant Conclusion, but can do so at a relatively modest cost, compared to what the Mere Addition Paradox might lead us to expect. It violates one of the \textit{prima facie} attractive principles that figure in the paradox, but only in letter and not in spirit.

\subsection{Negative value}
\label{s:negativevalue}

The last worry we'll consider is the most difficult, for saturationism and for variety-sensitive axiologies in general. Saturationism as we've presented it treats positive and negative value symmetrically: Just as similar goods have diminishing marginal value, similar bads have diminishing marginal \textit{dis}value. And just as more varied goods are better, more varied bads are worse. But the negative side of these symmetries is much less intuitive than the positive side.

If bads have diminishing marginal disvalue, and more specifically if the \textit{total} disvalue of any given bad is bounded as saturationism asserts, then in some circumstances an enormous quantity of bad can be outweighed by a tiny quantity of good---specifically, when the bad in question is already abundant, and the good is otherwise scarce. If more varied bads are worse, then we can make the world better by replacing a mild but exotic sort of ill-being in someone's life with a greater quantity of mere garden-variety suffering---a particularly counterintuitive sort of Pareto violation.

Since saturationism treats positive and negative value as separable, we can tinker with the positive and negative parts of its value function independently: if we wanted to break the symmetry and treat the two sides of the value scale differently, we could easily do so. Should we?

There are two distinct questions here: Do bads have diminishing marginal disvalue? And are more varied bads worse?

On the first question, our view is relatively straightforward: Monoculture resistance requires that any given good have diminishing marginal value (and, more strongly, bounded total value). Otherwise a perfectly homogeneous world could be made arbitrarily good. But if goods have diminishing marginal value and bads do not, then in a large world, we end up with an axiology that is \textit{de facto} extremely ``negative-leaning'', giving marginal bads vastly greater weight than marginal goods. Some might find this attractive or acceptable, but we don't. Perhaps suffering should carry very great moral weight in comparison to happiness, but it shouldn't do so merely in virtue of the size of the universe. (This is one of the absurdities involved in Parfit's ``Absurd Conclusion'' \citep[Ch.\ 18]{parfit1984reasons}.)
So we think that any plausible axiology that satisfies monoculture resistance probably has to accept that bads as well as goods can have diminishing marginal significance.\footnote{In addition, if we want a bounded value function in order to escape fanaticism about tiny probabilities of extreme outcomes (as suggested in \S \ref{s:sellingPoints}), then bads must have diminishing marginal disvalue.}

It's a separate question, however, whether \textit{variety} of bads has any noninstrumental significance. The saturationist could hold that, while there are many positive properties, there is only a single negative property (e.g., \textit{suffering} or \textit{frustration}), with a very large value potential. In this case, although bads would have diminishing marginal disvalue, there would be no such thing as evaluatively significant variety of bads.

We're agnostic on whether this is the right move. The idea that more varied bads are worse is not \textit{entirely} counterintuitive. When we are enduring bads, we often take solace in the knowledge that we're not alone, that others have gone through similar hardships, even when we gain no instrumental advantage from that fact; it does seem somehow worse to be the lone sufferer of some new kind of torment. And we usually imagine Hell (the worst of all possible worlds) as involving an infinite variety of tortures, rather than infinite repetition of a single maximally unpleasant torture. Still, these intuitions are certainly open to alternative interpretations, and are anyway weaker than our pro-variety intuitions about goods. We therefore leave it open whether there are evaluatively significant distinctions between bads, of the sort that the saturationist value function should take cognizance of.\footnote{The literature contains a range of opinions on this question. \citet[\S 3.7]{livermore2024valuing} favors asymmetry, arguing that variety is relevant only to the value of positive experiences. Baum and Owe tentatively side with symmetry, writing that ``[p]erhaps there is a disvalue to the existence of a type of pain, making it better to have fewer types'' \citep[p.\ 17]{baum2024intrinsic}.
Chappell is also sympathetic to symmetry, though he doesn't commit himself \citep[\S 2.2]{chappellMSvalue}.}

Like the possibility of Pareto violations, the question of negative value is a challenge that confronts any variety-sensitive axiology. Given that our intuitions are asymmetric in a way that lacks any obvious explanation, we face a choice between a seemingly arbitrary asymmetry and a counterintuitive symmetry. This is perhaps the hardest and most important choice point for the project of incorporating variety into formal axiology.

\section{Conclusion}
\label{s:conclusion}

Every extant theory of the overall value of possible worlds has major intuitive drawbacks: total utilitarianism implies the Repugnant Conclusion, average utilitarianism the Sadistic Conclusion, and so on. One widely shared drawback is an indifference to variety and, arguably, a \textit{de facto} preference for monoculture. This issue has received only limited attention in formal axiology, but is likely to become more salient as new technologies make possible both much more varied and much more homogeneous futures.

Indifference to variety is an intuitive defect, but is it a real defect? We don't know. Valuing variety comes with real costs---in particular, giving up unrestricted Pareto and Separability, and being forced to say something not entirely satisfactory about negative value. Perhaps we should take these costs as a sign that our intuitions in favor of variety are misguided.
But insofar as we take pretheoretical intuitions seriously in axiology, the value of variety is a data point about as clear as any other, and we should at least consider how it might be accommodated.

The strongest arguments against valuing variety are those that emphasize the separate and fundamental moral significance of each individual welfare subject. Why should one person's joy matter less because others have already experienced similar joys? And how could making an experience worse from the point of view of the person whose experience it is make things better from the point of view of the universe? Your experiences matter morally because of how they affect you, and because \textit{you} matter morally. These sorts of thoughts lend powerful support to principles like Pareto that variety-sensitive views are likely to violate.

The most compelling reasons for valuing variety, conversely, may come from metaphysical views that blur or erase the boundaries between individual welfare subjects. On the one hand, those who accept what \citet{broome1991weighing} calls a ``disuniting metaphysics'', on which there is no deep or morally significant unity between the experiences at different times that make up an individual life, may find ``individualist'' principles like Pareto less intuitively compelling. Such a disuniting metaphysics might also be combined with the idea that qualitatively very similar experiences are not wholly numerically distinct---for instance, that two  copies of the same consciousness-inducing computation running side by side produce a number of distinct conscious experiences that is more than one but less than two.\footnote{For exploration of this idea, see for instance \citet{bostrom2006quantity}, \citet{gomez2022slicing}, and \citet{schwitzgebel2026counting}.} A view like saturationism, then, might just represent a proper counting of token experiences.

On the other hand, the non-separability of variety-sensitive axiologies might also be more appealing to those who accept an extreme ``\textit{uniting} metaphysics'', according to which all apparently distinct conscious minds are in fact united in a single, universal welfare subject \citep{zuboff1990one,zuboff2025finding,kolak2004you}. The evaluative significance of variety of experience is most intuitively compelling, and the non-separability it implies most acceptable, when considering different experiences \textit{within} the life of a single individual. If \textit{all} experiences in fact belong to a single individual, then the distinction between personal and impersonal value vanishes, Pareto is a non-issue, and non-separability seems only natural.

Exploring these metaphysical possibilities and their axiological implications is a task for another occasion. Our aim in this paper has been to describe one way of incorporating considerations of variety into axiology, whatever one's ultimate motivations for doing so.
We have also tried to highlight some of the choice points we face in attempting to precisify the value of variety, both between saturationism and alternative approaches like group prioritarianism, and within the formal framework of saturationism. As we hope this exploration makes clear, there is a playground of largely unexplored possibilities here for formal axiologists. And as humanity faces sharper choices between more varied and more homogeneous possible futures, there will be increasing impetus to explore those possibilities.

\section*{Acknowledgments}
For helpful feedback on earlier versions of this paper, we are grateful to Heather Browning, Krister Bykvist, Lucius Caviola, Kenny Easwaran, Tomi Francis, Hilary Greaves, Thomas Hurka, Harvey Lederman, Harry Lloyd, Andreas Mogensen, Jacob Nebel, Gary O'Brien, Toby Ord, Arjun Panickssery, Richard Pettigrew, Jeffrey Russell, Eric Schwitzgebel, Teruji Thomas, Elliott Thornley, Hayden Wilkinson, and audiences at the 2025 McGill Axiology Workshop and the University at Buffalo.

\printbibliography
\end{document}